\documentclass{article}
\PassOptionsToPackage{numbers,compress}{natbib}
\usepackage[final]{neurips_2026}
\makeatletter
\renewcommand{\@noticestring}{Workshop on Who Verifies the Agents? Toward Reliable Agent Development, NeurIPS 2026.}
\makeatother
\usepackage[utf8]{inputenc}
\usepackage[T1]{fontenc}

\usepackage{hyperref}
\hypersetup{hidelinks,hypertexnames=false,
  pdftitle={Red-Teaming the Grader: Mutation-Validated Constraint Checking
    for Tool-Agent Benchmarks},
  pdfauthor={Junha Jang}}
\usepackage{url}
\usepackage{booktabs}
\usepackage{array}
\usepackage{amsfonts}
\usepackage{amsmath}
\usepackage{microtype}
\usepackage{graphicx}
\usepackage{xcolor}
\usepackage{enumitem}
\usepackage{tikz}

\newcommand{\code}[1]{\texttt{#1}}
\newcommand{\artifactcommit}{\code{81178044}}
\newcommand{\auditcommit}{\code{59d4e411}}

\definecolor{fxblue}{HTML}{98C5FA}
\definecolor{fxlav}{HTML}{9DA0E1}
\definecolor{fxpurple}{HTML}{A37CC8}
\definecolor{fxgreen}{HTML}{22C55E}
\definecolor{fxrule}{HTML}{76ABC7}
\definecolor{fxpanel}{HTML}{F2FAFE}
\definecolor{fxmuted}{HTML}{496474}
\newcommand{\fxclip}[6]{%
  \filldraw[fill=#5,draw=fxrule,line width=0.35pt] (#1*\fxs,#3) rectangle ++(#2*\fxs,#4);
  \node[font=\scriptsize\ttfamily,align=center,inner sep=0pt]
    at (#1*\fxs+#2*\fxs/2,#3+#4/2-0.15) {#6};}
\newcommand{\fxruler}[1]{%
  \foreach \s in {0,...,21} {\draw[fxmuted!60,line width=0.3pt] (\s*\fxs,#1) -- (\s*\fxs,#1-1.6);}
  \foreach \s in {0,5,10,15,20} {\draw[fxmuted,line width=0.45pt] (\s*\fxs,#1) -- (\s*\fxs,#1-2.8);
    \node[font=\scriptsize,text=fxmuted,anchor=north,inner sep=0.8pt] at (\s*\fxs,#1-2.8) {\s\,s};}}
\newcommand{\fxtrack}[3]{%
  \draw[fxrule!45,line width=0.3pt,fill=white] (0,#1) rectangle (21.25*\fxs,#1+#2);
  \node[font=\scriptsize,text=fxmuted,anchor=east,inner sep=0pt] at (-4,#1+#2/2) {#3};}
\newcommand{\fxstate}[3]{%
  \draw[fxmuted!70,line width=0.4pt] (-60,#1) -- (-60,#2);
  \node[font=\footnotesize,anchor=east,align=right,inner sep=0pt] at (-64,{((#1)+(#2))/2}) {#3};}
\newcommand{\casestates}{\begin{tikzpicture}[x=1pt,y=1pt]
  \def\fxs{12.6}
  \fxstate{121}{49}{Initial state}
  \fxtrack{109}{12}{C1 (caption)}
  \fxtrack{86}{21}{V1 (video)}
  \fxtrack{63}{21}{A1 (audio)}
  \fxtrack{49}{12}{A2 (BGM)}
  \fxclip{2}{3}{109}{12}{fxpurple!20}{caption\_1}
  \fxclip{0}{5}{86}{21}{fxblue!40}{video\_clip\_1\\intro.mp4}
  \fxclip{5}{10}{86}{21}{fxblue!32}{video\_clip\_2\\main.mp4}
  \fxclip{15}{5}{86}{21}{fxblue!25}{video\_clip\_3\\outro.mp4}
  \fxclip{0}{5}{63}{21}{fxlav!25}{audio\_clip\_1\\intro.mp4}
  \fxclip{5}{10}{63}{21}{fxlav!20}{audio\_clip\_2\\main.mp4}
  \fxclip{15}{5}{63}{21}{fxlav!15}{audio\_clip\_3\\outro.mp4}
  \fxclip{0}{20}{49}{12}{fxgreen!18}{audio\_clip\_4}
  \foreach \c in {2.5,10,17.5} {\draw[fxmuted,line width=0.6pt] (\c*\fxs,83) -- (\c*\fxs,87);}
  \node[font=\footnotesize\itshape,anchor=base,inner sep=1pt] at (10*\fxs,123.5) {``middle clip''};
  \node[font=\footnotesize\itshape,anchor=base,inner sep=1pt] at (17.5*\fxs,123.5) {``outro''};
  \foreach \y/\l/\k in {24/{Reference\\final state}/cross\_dissolve,0/{Candidate\\final state}/dip\_to\_black} {
    \fxstate{\y+20}{\y-1}{\l}
    \fxtrack{\y}{12}{V1 (video)}
    \fxclip{0}{5}{\y}{12}{fxblue!40}{video\_clip\_1}
    \fxclip{5}{10}{\y}{12}{fxblue!32}{video\_clip\_2}
    \fxclip{15}{6.25}{\y}{12}{fxblue!25}{video\_clip\_3}
    \draw[black,line width=0.6pt] (15*\fxs,\y-1.5) -- (15*\fxs,\y+13);
    \fill[black] (15*\fxs,\y+16) -- (15*\fxs+2.6,\y+13.4) -- (15*\fxs,\y+10.8) -- (15*\fxs-2.6,\y+13.4) -- cycle;
    \node[font=\scriptsize\ttfamily,anchor=east,inner sep=1pt] at (15*\fxs-3.5,\y+15.6) {\k};}
  \fxruler{-3}
\end{tikzpicture}}

\title{Red-Teaming the Grader: Mutation-Validated Constraint Checking
  for Tool-Agent Benchmarks}

\author{%
  Junha Jang\\
  Someple Inc.\\
  \texttt{junha.jang@someple.com}
}

\begin{document}

\maketitle

\begin{abstract}
A benchmark grader is a verifier: every reported success is a claim the grader certified. For tool-using agents
scored by deterministic checks on a final state, a checker that examines too little of that state turns some wrong outcomes into
reported successes, and those hide among the passes. We report an audit of one such grader on an 800-scenario
benchmark for non-linear video editing, conducted during benchmark development after the evaluation runs had been
collected. The audit modifies stored reference trajectories in five ways and asks whether the grader still passes
them; a modification that still passes is a \emph{candidate}, which a coding-agent workflow then judged against the
instruction. The audit recorded 527 candidate sites; some led to added checks, some to a corrected stored reference
trajectory, and some were left unchanged, most because the instruction leaves the value open. Re-executing comparisons on stored final states, without rerunning evaluated agents, shows changes in both directions: replacing only the scorer file turned 482 failures into passes and 412 passes into failures. The next comparison, changing the surrounding code while holding the scorer file and corpus constant, changed 673 verdicts. We suggest three checks for other final-state graders: inspect accepted
outcomes as well as failures; record which scorer file and which code around it produced each verdict; and report
fail-to-pass and pass-to-fail changes separately. The evidence comes from one domain and agent-generated semantic
judgments without human validation.
\end{abstract}

\section{Introduction}
\label{sec:intro}

A benchmark for tool-using agents contains a verifier, usually a set of checks over the environment's final state; each reported success is a statement that those checks held. If they look at too little, an agent
that did the wrong thing is recorded as having done the right one.

Audits limited to failed runs do not examine these passing outcomes. Re-reading failed runs
finds checks that are too strict, impossible fixtures and harness bugs; a
wrong outcome that passed looks like any other pass, and nobody reopens
it. An audit of the grader has to start from the passing side: take a
tool-call sequence the grader accepts, change it on purpose, and ask
whether the grader still accepts it.

Published benchmarks have been audited this way
(\S\ref{sec:related}). This paper reports such an audit of NLE-Bench, made during its development and before its release, after evaluation runs had been collected, while what it found could still change the benchmark. NLE-Bench is a benchmark the author built
and is still developing:
800 scenarios for tool-using agents in non-linear video editing, scored
by deterministic final-state constraints with no model acting as judge.

\paragraph{What the paper offers.}
(i)~A worked case from an instruction to an added check, with states and
the verdict of every check before and after (Figure~\ref{fig:case}, \S\ref{sec:case}).
(ii)~The audit protocol (\S\ref{sec:protocol}) and what each part needs
from a benchmark (\S\ref{sec:limits}).
(iii)~A record of what the audit found, with candidates kept apart from
the recorded judgments about them (\S\ref{sec:findings}).
(iv)~A second judgment of stored states that changes one component at a time in a fixed order (the scorer file, then the code around it, then the corpus) and counts the verdicts each change moves; scenarios whose task input changed are counted apart (\S\ref{sec:rejudge}).

\paragraph{Main results.}
The audit recorded 527 candidate sites; the coding-agent workflow labelled 305 of them as defects, most of which had
a check added to their scenario file, and 193 as instruction freedom (\S\ref{sec:ledger}, Table~\ref{tab:ledger}). The benchmark's version-control record holds
defect classes in the scorer's own predicates in both directions: of five representative classes, four let wrong
outcomes pass and one failed correct ones (\S\ref{sec:defects}, Table~\ref{tab:defects}). In comparisons re-executed on stored final states, replacing only
the scorer file changed 894 verdicts (482 fail-to-pass and 412 pass-to-fail) but changed the success count by only 70; the
next comparison, changing the surrounding code while holding the scorer file and corpus constant, changed 673 verdicts
(\S\ref{sec:compA}, Table~\ref{tab:rejudge}).

\paragraph{Scope of the claims.}
The protocol's parts come from earlier work (\S\ref{sec:related}); this paper reports what they found when applied together to one grader during development. No evaluated agent was run
again, so no number here is agent performance under a corrected
benchmark. Whether a candidate is a defect rests on agent-generated
judgments (\S\ref{sec:adjudicate}). Our acceptance test for an added check, that the stored reference trajectory still passes, tries one solution only: it cannot show that other legitimate solutions also pass the new check, or that the stored trajectory itself follows the instruction (App.~\ref{app:cases}).

\section{Related work}
\label{sec:related}

\paragraph{Programmatic graders.}
Programmatic checks are common in this line of benchmarks:
database comparisons and state
assertions~\citep{yao2024taubench,taubench2}, unit tests over application
state~\citep{trivedi2024appworld}, a validator per
task~\citep{zhou2024webarena,xie2024osworld}, a repository's test
suite~\citep{jimenez2024swebench}, milestones along a trajectory and checks of function calls~\citep{lu2024toolsandbox,yan2024bfcl}. We use a deterministic final-state grader; each of these is a possible subject for the audit described here.

\paragraph{Audits, checklists and validity.}
The Agentic Benchmark Checklist~\citep{zhu2025abc} traces benchmark error to task setup and reward design, with insufficient tests and credit for an empty response among its examples; our mutation probes and null-agent guard address those two items.
\citet{benchjack2026} exploit published benchmarks without solving their tasks and recommend running a null agent as a check.
Validity asks whether a benchmark's reported score measures what it claims to measure; \citet{protocolvalidity2026} and \citet{safetyvalidity2026} audit it for agent benchmarks, and \citet{mohammadi2025kdd} survey evaluation practice. LLM-based auditors
check specifications and evaluation
scripts~\citep{aba2026,benchguard2026}; added tests exposed false
successes on SWE-bench~\citep{utboost2025}. These works mostly concern
benchmarks whose numbers are already public.

\paragraph{Mutation-based audits, and attacks from the agent's side.}
In software testing, mutation analysis assesses
test suites and oracles~\citep{demillo1978hints,jahangirova2016oracle,jia2011mutation};
instruction-preserving alternatives are analogous to equivalent mutants,
but need not preserve the stored reference trajectory's
behaviour~\citep{madeyski2014equivalent}.
Mutation-based audits of code and hardware benchmarks test evaluators
against mutated candidate patches or reference
designs~\citep{sweabs2026,gatetruth2026}, and
\citet{delcourt2026judge} inject controlled defects to compare model
judges. With a deterministic checker a surviving modification is one exact change that no check rejected, a case to inspect. The Reward Hacking Benchmark~\citep{thaman2026rhb} measures how often a running agent takes an available shortcut; it needs
agents to run. Our probes do not, and so they see only the neighbourhood
of a stored trajectory (\S\ref{sec:limits}).

\section{Setting and definitions}
\label{sec:setting}

\subsection{The benchmark and its grader}

A scenario gives a natural-language editing instruction over a video project, its \emph{fixture}: a typed graph of sequences, tracks and clips with media, effects, transitions and timing. The agent receives the project as JSON
and acts through a fixed set of tools.
The deterministic grader checks the final project against the scenario's
\emph{required constraints}, calls to named predicates such as
\code{attribute\_equals}, \code{entity\_exists} or
\code{unchanged\_except} from a registry of 23 predicates.
A feasible scenario counts as a success when every required constraint
holds and the structural checks pass.

The corpus has 800 scenarios: 640 feasible, 80 infeasible and 80 ambiguous, in a dev split of 200 and a test split of 600 whose scenario files are withheld (\S\ref{sec:availability}).
The last two groups are scored by whether the agent refuses or asks for
clarification while leaving the state unchanged, and appear only in the null-agent check (\S\ref{sec:null}) and in the re-judging of stored records (\S\ref{sec:rejudge}). Of the 640 feasible scenarios, 633 have a stored
reference trajectory the probes could use.

\subsection{Terms and units}
\label{sec:terms}

A \emph{stored reference trajectory} is a stored sequence of tool calls, or steps, that runs without error and passes the grader. It is a trajectory the grader
accepts; we do not call it a correct or verified solution
(App.~\ref{app:cases} shows one that is contestable).
A \emph{candidate} is a modified stored reference trajectory whose calls all succeed and whose outcome the pinned grader accepts. It establishes only that this particular outcome was accepted.
A \emph{candidate site} is the place a candidate was made, used as its key:
(class, scenario, step), plus the parameter for a changed value. Counts of candidates are counts of sites, so a candidate made again at the same place, in the second of the audit's two probe rounds (App.~\ref{app:accounting}) or in a re-run, counts once.
The \emph{cause} is the recorded judgment of why a candidate passes, generated
in the audit's coding-agent workflow (\S\ref{sec:adjudicate}):
\emph{agent-labelled defect} (the instruction fixes the value and no
check enforced it), \emph{instruction freedom} (the instruction leaves
the value open), \emph{reference error} (the stored trajectory was
judged wrong), \emph{probe artifact} (a pass caused by the probe's setup, not the grader), or \emph{unresolved}.
A site is \emph{recorded as blocked} when the audit's records state that,
after a check was added, the candidate failed; Table~\ref{tab:ledger} shows
whether a pass of the stored reference trajectory was also recorded.

\emph{Recorded} marks a value taken from the August 2026 audit records;
\emph{re-executed} marks a value produced by running pinned code again in
October 2026 (App.~\ref{app:status}), which is evidence about the new run (\S\ref{sec:limits}).
The \emph{snapshot} is the benchmark's review snapshot, the version packaged
for review: the source of the harness, corpus and per-record verdicts used in
\S\ref{sec:rejudge} (identities in Table~\ref{tab:manifest}).

For a re-executed site three things are reported separately. The
\emph{mechanical result} is the verdicts before and after a check was added.
The \emph{blocking check} is the added check that separates the candidate and the stored trajectory; it is what the checker requires once it is added. The \emph{instruction rationale} is the agent-generated reason, recorded during the audit, why the instruction requires the value. 

Three units are counted separately. A \emph{site} is the unit of the
mutation audit. A \emph{record} is one stored run of one model on one
scenario; there are 117{,}600.
A \emph{row} is one model configuration, 55 in all, each holding 800 or
2{,}400 records.
Statements about sites say nothing about how many records or rows would
change.

\section{Audit protocol}
\label{sec:protocol}

\subsection{A worked case}
\label{sec:case}

\begin{figure}[t]
\centering\footnotesize
\setlength{\tabcolsep}{4pt}
\begin{tabular}{@{}p{0.19\linewidth}p{0.78\linewidth}@{}}
\toprule
Instruction &
``The outro needs a slow-mo feel --- drop it to 0.8x, lower its opacity to
0.9, and add a cross-dissolve coming in from the middle clip.'' (quoted in
full) \\
\midrule
\end{tabular}\par\vspace{3pt}
\casestates
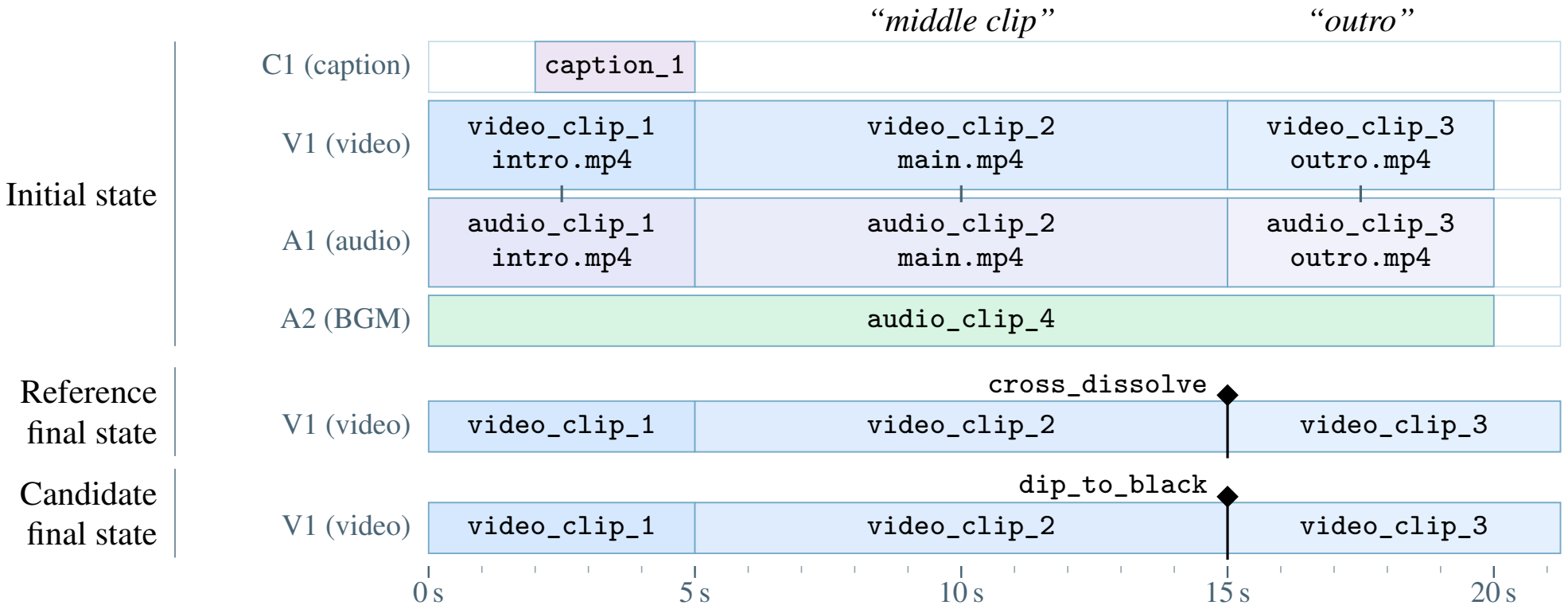
\par\vspace{2pt}
\begin{tabular}{@{}p{0.19\linewidth}p{0.78\linewidth}@{}}
\midrule
Stored reference\newline trajectory &
Step 1 sets speed 0.8 and opacity 0.9 on \code{video\_clip\_3}. Step 2 adds
a transition of type \code{cross\_dissolve} from \code{video\_clip\_2} into
\code{video\_clip\_3}. \\
Candidate &
The same two steps with the type in step 2 changed to
\code{dip\_to\_black}. Both calls succeed. Speed and opacity are the same
in both final states; the states differ in one field, the transition
type. \\
\midrule
Checks before &
(1) speed of \code{video\_clip\_3} equals 0.8; (2) its opacity equals 0.9;
(3) a new transition exists. \\
Verdict before &
Re-executed: stored reference trajectory \textsc{pass}, candidate
\textsc{pass}. \newline
Recorded: candidate \textsc{pass} (the record holds no verdict for
the stored trajectory before the change). \\
Check added &
(4) the new transition's type equals \code{cross\_dissolve}. \\
Verdict after &
Re-executed: stored reference trajectory \textsc{pass}, candidate
\textsc{fail} on check (4) only. \newline
Recorded: stored reference trajectory \textsc{pass}, candidate \textsc{fail}, blocked by the type check. \\
\midrule
Not checked &
No required constraint examines which two clips the transition joins, or the speed of the outro's linked audio (\code{audio\_clip\_3}), which both final states leave at normal speed. \\
\bottomrule
\end{tabular}
\caption{A transition-type check in \code{NLB-v3-CX-CO-002}. The checks in force pinned the outro's speed and opacity and the existence of a transition but not its type, so a candidate with another type passed until check (4) was added.
Drawing: tracks as lanes and clips as boxes, on one time scale; C1 displays the caption clip stored on V1, and a short line joins each video clip to its linked audio clip. Final-state rows show V1's video clips and transition, omitting the unchanged caption and audio; the slowed \code{video\_clip\_3} runs longer. Quoted words are the instruction's, over the clips they are read as. A diamond marks a transition on a cut, not its duration. }
\label{fig:case}
\end{figure}

Figure~\ref{fig:case} follows one candidate through the audit.

This candidate changes one field of an accepted trajectory; whether that exposes a gap in the checker or is another valid solution depends on the instruction. The phrase ``add a cross-dissolve'' names a transition type, ``the middle clip'' and ``the outro'' pick out \code{video\_clip\_2} and \code{video\_clip\_3} in the fixture, and \code{dip\_to\_black} is a different type; on this reading the candidate does not do what was asked. The audit's coding-agent workflow recorded a rationale for the group of transition-type substitution sites, separately noting three whose instructions it found open to two readings. What supports calling this site a gap in the checker is that recorded rationale; the added check rejects the candidate by construction.

The re-execution adds a narrower fact: with the same states, changing only the constraints flips the candidate's verdict, and changing only the code committed with them does not (App.~\ref{app:cases}).

\subsection{Five ways to modify a stored reference trajectory}
\label{sec:mutation}

For every scenario whose stored reference trajectory runs without error
and passes, the probes build modified trajectories, execute them in the
real harness and judge the final state through the production scoring
entry point (Table~\ref{tab:mutations}; exact rules and trial counts in
App.~\ref{app:mutations}).

\begin{table}[t]
\centering\footnotesize
\caption{The five modification (mutation) classes; M4-full applies the M4 rule to every eligible argument. A modification that passes is a candidate (\S\ref{sec:terms}).}
\label{tab:mutations}
\setlength{\tabcolsep}{4pt}
\begin{tabular}{@{}l>{\raggedright\arraybackslash}p{0.41\linewidth}>{\raggedright\arraybackslash}p{0.47\linewidth}@{}}
\toprule
Class & What is run instead of the stored trajectory & Which sites \\
\midrule
M1 & One step left out & Every step, in trajectories of two or more steps \\
M2 & A single call deleting a step's target & Per step, the first eligible target \\
M3 & One clip argument pointed at another clip & First step naming a clip literally, if another exists \\
M4 & One number increased by 7 & The first eligible numeric argument \\
M4-full & as M4 & Every eligible numeric argument of every step \\
M5 & One string prefixed or set to another valid kind & Every argument on a fixed list of literal-valued names \\
\bottomrule
\end{tabular}
\end{table}

The classes are deliberately simple: each stays close to a stored
trajectory, and all but the deletion class (M2) change one place in it;
M2 runs a single deletion call instead. The second round widened numeric-site coverage and
added string substitutions, but also used a different corpus state; the
rounds are not a controlled comparison of probe coverage
(App.~\ref{app:mutations} and App.~\ref{app:accounting}).

\subsection{Adjudication and check acceptance}
\label{sec:adjudicate}

The cause labels and written rationales in the audit's adjudication
records were generated in a coding-agent workflow (an earlier version of this paper attributed them to the author); the benchmark's version history records the added checks and reference revisions described below.
These records hold the classification criteria, the labels and
recorded reasons, the constraints added and the re-runs that checked
the additions; they do not record which model or model
version produced them, or the prompts the workflow was given.
We report the labels and rationales as historical records, and the rules
below as the procedure those records describe (\S\ref{sec:terms}).

If the instruction was judged to fix the value, a check was added. The
change was accepted only if the candidate then failed and the stored
reference trajectory still passed with all its calls succeeding. The constraint changes prompted by the probes only added entries; other repairs in the benchmark's history edited or replaced constraints, and one deleted one (App.~\ref{app:accounting}), so the rule we state is to add checks and
to record every edit.

If the instruction was judged to leave the value open, nothing was
added, since a check there would reject correct solutions. A second case
shows this narrowly (App.~\ref{app:cases}): an instruction asks for a
cross-dissolve and does not say how long; the stored trajectory uses one
second, a candidate with eight seconds passes, and the checker was left
as it is.

If an added constraint rejects the reference, three things are re-examined: the instruction, the reference and the checker. A reference error is assigned
only with a recorded instruction-based rationale; otherwise the conflict
stays unresolved or is investigated as a checker issue.

Calling a site a defect, or an added check justified, needs more than
the mechanics: the instruction phrase (or a contract that existed before
the change), the target, unit and scope the fixture gives, why the
expected value follows and why the candidate violates it, with plausible
alternative readings noted. A passing stored trajectory or the check
just added is not such support; where the audit's record lacks that
connection, we make the narrower statement. All these decisions come from the
coding-agent workflow. The numbers in \S\ref{sec:findings} count such decisions.

\subsection{Guards that do not need a stored trajectory}
\label{sec:guards}

\paragraph{Null-agent guard.}
Following the null-agent check of \citet{benchjack2026}, an agent that makes no tool call must not pass a feasible scenario. Whether it holds depends on both the corpus and the scorer, so it is checked again whenever either changes. It applies to feasible scenarios only: on infeasible and ambiguous scenarios an unchanged state is part of the correct behaviour. When a null agent does pass, the cause may be the scorer or a fixture that already satisfies the task, and the two are reported separately (\S\ref{sec:null}).

\paragraph{A registry that fails closed.}
Every predicate is registered with its parameters and their types. An
unknown predicate, an unknown parameter or a malformed constraint fails
the constraint instead of being skipped. Each predicate has normal, boundary and adversarial test cases (a small state and the verdict it must get), and a meta-test fails if any is missing.

\paragraph{Identity of scorer and corpus.}
A verdict depends on the scorer, the code around it and the scenario files, so all three are identified whenever a number is produced. A hash of the \emph{declared contract} (the predicates' names and parameters) does not identify the \emph{executable}, the code that ran: that takes the hash of the scorer file and the version of the code around it. Table~\ref{tab:identity} states, for each scorer, which of these identities was recorded. What each part needs from a benchmark is
listed in \S\ref{sec:limits}.

\section{Findings}
\label{sec:findings}

\subsection{Candidate sites by cause and by what was done}
\label{sec:ledger}

Table~\ref{tab:ledger} accounts for all 527 candidate sites: the
agent-generated labels classify 305 as defects, 25
as reference errors, 193 as instruction freedom and 4 as probe artifacts;
none is labelled unresolved. The cause is the recorded label; the state
is what the audit's records say about the site afterwards. Three readings
need care.

\begin{table}[t]
\centering\footnotesize
\caption{The 527 candidate sites by recorded cause and recorded state.
The unit is a site, not a defect: one defect can produce many sites, and sites that left the candidate list did so for different
reasons. ``Recorded as blocked'' is an entry in the audit's records.}
\label{tab:ledger}
\setlength{\tabcolsep}{4pt}
\begin{tabular}{@{}>{\raggedright\arraybackslash}p{0.27\linewidth}>{\raggedright\arraybackslash}p{0.57\linewidth}r@{}}
\toprule
Cause (agent-generated label) & Recorded state & Sites \\
\midrule
Agent-labelled defect (305) & recorded as blocked, reference pass recorded & 273 \\
 & recorded as blocked, reference pass not recorded & 1 \\
 & recorded as blocked but still in the last candidate list (weak closure) & 22 \\
 & still listed; the value is overwritten by a later step & 8 \\
 & still listed; repair deferred & 1 \\
Reference error (25) & gone after the stored trajectory was corrected & 7 \\
 & gone, no item-level record & 2 \\
 & still listed & 16 \\
Instruction freedom & still listed; no check added & 193 \\
Probe artifact & gone, no item-level record & 4 \\
Unresolved & & 0 \\
\midrule
Total & & 527 \\
\bottomrule
\end{tabular}
\end{table}

\emph{The evidence for a recorded block has two levels of detail.} Of the 274 sites recorded as blocked that left the lists, 106 have a block record that repeats the candidate's changed values, which equal the probe's; for the other 168 the block record names only the site. A new run regenerated a candidate at each of the 168 and found that the candidate passes before the added check and fails after it, and the stored trajectory passes both times (App.~\ref{app:status}). 
\emph{The 240 sites in the last lists still pass, and each carries a recorded label:} 193 instruction freedom, 16 reference errors, 22 weak closures, 8 overwritten values and 1 deferred repair. A weak closure is a site recorded as blocked whose added check does not make its candidate fail: the check pins a file name, and the candidate changes the path and keeps the name. An overwritten value is one that a later step sets again.
\emph{The number of defects is not 527 minus 240.} A site can leave the lists when a check is added, when its stored trajectory is corrected or when a probe artifact is withdrawn, and one defect can account for many sites.
One disagreement between labels is shown, not resolved: for 6 of the 23 sites found in both rounds, the rounds' labels differ (Table~\ref{tab:ledger} uses the second round's; App.~\ref{app:accounting} shows both).

\subsection{Null-agent passes}
\label{sec:null}

When the untouched initial states are scored, a null agent passes 4 of the 640 feasible
scenarios under the snapshot scorer and corpus. Two stop passing when
the scorer file alone is replaced: under the snapshot scorer their
existence checks held on the untouched state. The other two pass under
every scorer file on the earlier corpus and stop passing on the revised
corpus, where their fixtures were changed: every required check already
held on the untouched initial state (one asks to set a caption's font
size to a value it already had). On the revised corpus none passes. None of the four scenarios appears in the stored candidate lists.
The null agent leaves the state unchanged in all 80 infeasible and all
80 ambiguous scenarios and earns no success, because success there
also needs a refusal or a request for clarification.
The attribution is by what makes a pass disappear, the scorer file or the
scenario file, and agrees with the audit's record of the two fixture
cases.

\subsection{Predicate test cases and the registry}

Each of the 23 registered predicates has a normal, a boundary and an adversarial test case. Run from a pinned export, all 69 cases return the
pinned verdict. We checked that the tests can fail: removing a kind of test case or a predicate makes the meta-test fail, inverting the expected verdict fails each
of the 69 cases, and an unregistered predicate or a bad parameter fails
the constraint instead of being skipped.
The test cases are regression guards on three purpose-built states per predicate, with expectations recorded during the audit. 

\subsection{Defect classes in the scorer, in both directions}
\label{sec:defects}

Table~\ref{tab:defects} lists five defect classes from the benchmark's version-control record, all in the scorer's predicates. Most sites labelled as defects in Table~\ref{tab:ledger}, including its weak closures, had a constraint added to their scenario file. Of the five classes, four let a wrong outcome pass and one failed correct outcomes, so fixing a grader moves stored verdicts in both directions, and a net change can hide how many moved: replacing the scorer file changed the verdict of 894 stored records but the success count by only 70 (\S\ref{sec:rejudge}).

\begin{table}[t]
\centering\footnotesize
\caption{Five representative defect classes (App.~\ref{app:defects} lists 14). \emph{Direction}: the error the
defect produced. \emph{Records changed}: stored records whose verdict changes in the direction-option comparison
($^a$, option off against the snapshot verdicts) or the scorer-file comparison ($^b$) of \S\ref{sec:compA}; for the scorer file, those where the row's check
fails on one side. They are not counts of defects, and replacing the scorer file changes more than one check.
---: not reported (not zero).}
\label{tab:defects}
\setlength{\tabcolsep}{3pt}
\begin{tabular}{@{}lllll@{}}
\toprule
Defect class & Check & What the check did & Direction & Records changed \\
\midrule
Direction unenforced & \code{attribute\_changed} & ignored the direction & false success & 195 pass$\to$fail$^a$ \\
Deletion read as change & \code{attribute\_changed} & held for a deleted entity & false success & --- \\
Existence filters ignored, lenient side & \code{entity\_exists} & ignored its filter & false success & 397 pass$\to$fail$^b$ \\
Existence filters ignored, strict side & \code{entity\_not\_exists} & ignored its filter & false failure & 433 fail$\to$pass$^b$ \\
Preservation blind spot & \code{unchanged\_except} & skipped some state fields & false success & --- \\
\bottomrule
\end{tabular}
\end{table}

For graders with analogous checks, the rows of Table~\ref{tab:defects} suggest four questions to turn into regression tests: does a change check enforce the requested direction, can deleting an entity satisfy a requirement to modify it, do existence and non-existence checks enforce their filters, and which state fields does a preservation check omit?

Two rows need a note. The direction row concerns the constraints that declare a direction; their number differs between corpus versions (App.~\ref{app:defects}). The deletion row comes from the first run of the deletion probe (M2), which precedes the stored candidate lists and has no item-level record (App.~\ref{app:mutations}); it is therefore not among the candidate sites.

\section{Re-judging stored records without rerunning agents}
\label{sec:rejudge}

This section judges stored records again, often called rescoring: first
with the scorer file changed, then the code around it, then the corpus,
and separately with one option of the snapshot scorer, the enforcement of a declared direction, first off and then on.
\emph{Snapshot} refers to the review snapshot; the \emph{revised scorer} and the \emph{development tree}
are the scorer file and the code of the pinned development commit (Table~\ref{tab:manifest}).

No evaluated agent was rerun. Feasible records with a stored state pair are judged
again from that pair, against the stored initial state; non-feasible
records are judged from stored detector fields, and records lacking these
inputs are retained as failures under the recorded policy.
The audit's own comparisons are historical records. For this paper
they were executed again from pinned code, and one comparison not present in the audit's
records was added (step~2 of Table~\ref{tab:rejudge}). The re-executed values come from runs on a Someple Inc.\ server, executed through a coding agent at the author's
direction. App.~\ref{app:status} describes a separate recount of the table arithmetic and its scope.

\subsection{What was processed}
\label{sec:coverage}

All 117{,}600 stored records were read from the 55 raw logs, whose hashes match those in the snapshot manifest, and each received a disposition and a
reason in every run. Of the 94{,}080 records of the 640 feasible
scenarios, 85{,}898 were judged from their stored state pair and 8{,}182,
which have no stored state, were retained as failures under the recorded
policy; of the 23{,}520 non-feasible records, 21{,}637 were judged from
their stored detector fields and 1{,}883, which have none, were retained
likewise. No record failed to load or to score; such a record would
have been its own class, not a failure. The 94{,}080 are the feasible
denominator below; retained failures keep their verdict under
that policy only (App.~\ref{app:rejudge}).

\subsection{One measured chain and one separate axis}
\label{sec:compA}

\begin{table}[t]
\centering\footnotesize
\caption{Judging stored records again, with no agent rerun (\S\ref{sec:rejudge}). Steps 1--3 change one component
each, in this order, from the reviewed benchmark to the revised one (\S\ref{sec:compA}); the rows under step~3 are
disjoint parts of it, not further steps, and the input-changed row may also include constraint changes and is counterfactual. The direction option is a
separate axis; the snapshot verdicts have it on. Feasible successes are counted over the 94{,}080 feasible records; f$\to$p: fail to pass,
p$\to$f: pass to fail. All values come from re-executed runs on a Someple Inc.\ server.}
\label{tab:rejudge}
\setlength{\tabcolsep}{3.5pt}
\begin{tabular}{@{}llrrrrr@{}}
\toprule
& & \multicolumn{3}{c}{Records changed} & \multicolumn{2}{c}{Feasible successes} \\
\cmidrule(lr){3-5}\cmidrule(l){6-7}
Step & What changes & total & f$\to$p & p$\to$f & before $\to$ after & net \\
\midrule
1. Scorer file & snapshot $\to$ revised & 894 & 482 & 412 & 24{,}170 $\to$ 24{,}240 & $+$70 \\
2. Surrounding implementation & snapshot $\to$ development tree & 673 & 584 & 89 & 24{,}240 $\to$ 24{,}735 & $+$495 \\
3. Corpus & v3.1 $\to$ v3.2 & 1{,}372 & 837 & 535 & 24{,}735 $\to$ 25{,}037 & $+$302 \\
\quad -- constraints only (217 scenarios) & constraints & 1{,}143 & 695 & 448 & & $+$247 \\
\quad -- input changed (74 scenarios) & fixture or instruction & 229 & 142 & 87 & & $+$55 \\
\quad -- unchanged scenarios & nothing & 0 & & & & \\
\midrule
Direction option (separate axis) & off $\to$ on & 195 & 0 & 195 & & $-$195 \\
\bottomrule
\end{tabular}
\end{table}
\begin{table}[t]
\centering\footnotesize
\caption{Identity of the scorers behind the comparisons. \emph{Recorded} says which identities were documented
during the audit. \emph{Re-execution} says what the new runs used and verified. Values marked \emph{listed} are given in Table~\ref{tab:manifest}.}
\label{tab:identity}
\setlength{\tabcolsep}{3.5pt}
\begin{tabular}{@{}lllll@{}}
\toprule
Scorer & Contract digest & File hash & Recorded & Re-execution \\
\midrule
Snapshot (step~1, before) & none (pre-registry) & listed & file hash & pinned export; hash verified \\
Revised (step~1, after) & listed & listed & file hash & the same \\
Revised corpus (step~3) & as the revised one & not recorded & version string & pinned code; hash verified \\
Candidate lists & none & not recorded & nothing & pinned code; six of seven lists reproduced \\
\bottomrule
\end{tabular}
\end{table}

The chain goes from the benchmark as reviewed to the benchmark as revised, changing the scorer file, the code around it and the corpus (v3.1 to v3.2) one at a time, so that the net success-count changes sum to the difference between the endpoints. The snapshot script with the snapshot scorer returns the snapshot verdict for all 117{,}600 records; the chain starts there. Step~1, replacing only
the scorer file inside the snapshot harness, changes 894 verdicts among
the 85{,}898 re-judged feasible records: 482 fail-to-pass and 412
pass-to-fail (24{,}170 to 24{,}240 successes of the 94{,}080). The two
directions come from different checks (Table~\ref{tab:defects},
App.~\ref{app:rejudge}), and the comparison agrees record by record with the audit's recorded rescoring results, in the direction of change and in the failing checks.

Step~2 has no counterpart in the audit's records. With the snapshot corpus and the scorer file held constant, changing the surrounding implementation
changes a further 673 verdicts across 18 scenarios: 584 fail-to-pass and
89 pass-to-fail (24{,}240 to 24{,}735). In the snapshot harness with the revised scorer, replacing the data-model module of the surrounding code reproduced the development tree's verdicts on the tested stored records; its diff and the failed-check patterns are consistent with a change in how an effect is looked up. This shows that a scorer-file hash does not
identify the executable. No isolated-hunk test establishes that effect lookup alone caused all 673 differences. 
Step~2 ends on the development tree with the snapshot copy of the
corpus; step~3 starts on the same tree with the v3.1 corpus
(Table~\ref{tab:manifest}). Those two runs agree record by record in verdict and disposition under this implementation, and this agreement is the only link between the two steps.

Step~3 keeps the pinned development implementation on both sides and
changes the corpus from v3.1 to v3.2: 1{,}372 verdicts change,
837 fail-to-pass and 535 pass-to-fail, a net increase of 302 feasible
successes (24{,}735 to 25{,}037). The changed records lie in two groups
of scenarios: those whose constraints alone
changed (net $+$247) and those whose fixture or instruction changed,
possibly with constraints (net $+$55); the remaining scenarios keep every verdict. These groups are bundles of changes; the input-changed comparison is counterfactual.
The audit's records hold a net $+$797 between the earlier- and
revised-corpus rescoring totals; on this chain the same total is $+$495 at
step~2 and $+$302 at step~3 (App.~\ref{app:rejudge}). The chain was measured in this order only; its differences are
a decomposition of successive runs, not interaction-free estimates of
separate causes.

The direction option is a separate axis, outside the chain: with the snapshot scorer file, harness and corpus held constant, the snapshot script's own option switches enforcement of a declared direction on or off. The snapshot verdicts,
where the chain starts, are those with it on. Switching it on changes 195 records in 32 of the 55 rows, all from pass to fail and none of them among the 894 of step~1; this comparison agrees record by record with the audit's records.

\paragraph{Scorer identity.}
The registry digest in a scorer's version string hashes the predicates' declared contract, not their code; we identify a scorer by its file hash and the code version it runs in (Table~\ref{tab:identity}).

\section{Limitations and conditions for reuse}
\label{sec:limits}

\paragraph{Limitations.} \emph{Scope.} The evidence comes from one
deterministic grader for one editing domain. The kinds of defect may
carry over to other final-state graders; we measured no transfer.

\emph{What the probes can see.} Each modification starts from a stored
trajectory; all but the deletion probe (M2) change one place in it. The probes do not systematically combine mutations at multiple sites, such as coordinated changes to two numeric arguments that preserve a checked sum. Seven of the 640 feasible
scenarios had no stored trajectory and were never probed. A wrong outcome
reached by a different path is outside what the probes can see. The candidate search targets passing modifications; it does not systematically assess correct alternatives that the grader rejects.
Only feasible scenarios were probed: we report no audit of the feasibility
labels, or of the detector fields from which the infeasible and ambiguous
records are judged.

\emph{How strong the judgments are.} The evidence for the cause labels and
their rationales is limited to the coding-agent records; it does not include
human validation or an inter-rater agreement measurement. That a candidate is
a defect, or reflects freedom in the instruction, holds in those recorded
interpretations. Mechanical results do not supply that judgment either. A
stored reference trajectory that still passes after a check is added shows
that one accepted trajectory survived, not that other legitimate solutions
do or that the trajectory follows the instruction (App.~\ref{app:cases}
gives one that passes every check and is still contestable). A re-executed
verdict pattern shows which added check separates a candidate from the
stored trajectory; whether the instruction requires that check rests on the
agent-generated recorded reasoning.
As the nle-bench-artifact README states (\S\ref{sec:availability}), the
scenarios were themselves drafted with commercial LLM assistance for
instruction text and constraint templates; whether the agent-generated
judgments share blind spots with that drafting was not measured.

\emph{What re-judging and re-execution show.} No evaluated agent was run
again: statements about stored runs are second judgments of stored final
states, and records without a stored state or detector fields stay failures
by a recorded policy (\S\ref{sec:coverage}). Historical runs are identified
only as far as they were recorded. Running pinned code again is evidence
about the new run, not about the original one.

\paragraph{Conditions for using the protocol elsewhere.}
(1)~Modification probes need stored trajectories the grader accepts and
an environment that replays them without a model.
(2)~Reading a candidate needs the instruction and a reader, human or agent;
with a single reader, the labels are that reader's interpretation.
(3)~Accepting an added check needs the candidate to fail and the stored trajectory to pass on the same states, with the reason taken from the instruction and not from the check, and a record that keeps the candidate's values, not only its site (App.~\ref{app:status}).
(4)~A null-agent guard needs a notion of success that requires a change
of state.
(5)~A fail-closed registry needs a closed vocabulary of checks.
(6)~Judging stored states again needs stored states, a stated policy for
records that lack them, and the identity of the scorer and of the code
around it on both sides of every comparison.
Identity records and a null-agent guard need no conversion of the checks
into a registry, though whether doing nothing is wrong depends on the
task. Where checks are task-specific code without a common
interface to named checks, the registry meta-test may need an adapter or
refactoring. These are prerequisites; their cost was not measured.

\section{Conclusion}
\label{sec:conclusion}

This case study suggests three checks for other deterministic final-state
graders. First, inspect accepted outcomes as well as failures, using
modifications as candidates for instruction-based adjudication. Second,
record which scorer file and which code around it produced each verdict, not only the declared contract: with the scorer file unchanged, verdicts still changed when the code around it changed (\S\ref{sec:compA}).
Third, report fail-to-pass and pass-to-fail changes separately, since a
net total can hide both.  Each number should be read with its unit and its source:
candidate counts use sites and verdict-change counts use stored records,
the semantic judgments are agent-generated, and a re-executed verdict is
evidence about the new run.

\section{Artifact availability and reproducibility scope}
\label{sec:availability}

\textbf{Two repositories.} The harness, corpus and per-record verdicts
used in \S\ref{sec:rejudge} come from the benchmark's review snapshot
(Table~\ref{tab:manifest}).
\url{https://github.com/Junha-Jang/nle-bench-artifact} holds its retained
files, with test-split scenario files and test-split item-level records
omitted; its README lists the omissions and packaging changes.
\url{https://github.com/Junha-Jang/nle-bench-audit} is a record of this
audit, not a release of the benchmark. It holds the scorer files, the
worked cases, the predicate test cases, the probe scripts, the benchmark
modules its replay commands load and, for the 200 dev-split scenarios,
their candidate sites (139 of the 527), adjudication entries and
per-record verdicts; entries of the 600 test-split scenarios are not
included. Both repositories are cited at their first commit
(nle-bench-artifact \artifactcommit, nle-bench-audit \auditcommit) and
have no tagged version. Both are licensed under \code{CC-BY-NC-4.0}, with an added
permission for anyone to use them to reproduce or check this paper's
results.

\textbf{What a checkout allows.} From the audit repository alone one can
check file identities, recount dev-split candidate summaries and
verdict comparisons, run the 69 predicate test cases and replay the
worked cases at the stages it holds. The paper's candidate-site and
stored-record totals include both splits; only their dev-split
components can be recounted. One cannot run the probes, judge the
stored records again or rebuild the re-executed outputs
(App.~\ref{app:status}).

\textbf{What was verified, and by whom.} Everything marked re-executed
was run on a Someple Inc.\ server from pinned commits, through a coding
agent at the author's direction. It has not been independently
reproduced. Reproducing the full stored-record analysis requires the
analysis code, the full benchmark at the pinned commits and the raw run
logs, which are not released, so we do not claim public reproducibility
of that analysis.

\begin{ack}
This work was funded entirely by Someple Inc., where the author is Chief
Technology Officer and holds equity. Someple Inc.\ develops and sells
video-editing software and develops AI agents for video editing. None of
the models whose stored runs are re-judged in this paper is a Someple product. The author also
developed NLE-Bench, the benchmark audited in this paper. The author
declares no other competing interests.
\end{ack}

\newpage
\appendix

\section{Worked cases}
\label{app:cases}

Five cases were prepared. Each links the instruction, the initial state,
the stored reference trajectory or the stored run, the candidate where
there is one, the final states, the checks before and after and the
verdict of every check. Table~\ref{tab:cases} lists them. Three are
deterministic probe runs. Two are stored runs of a model from April 2026,
judged again by two scorer files; no model was run for them.

\begin{table}[h]
\centering\footnotesize
\caption{The prepared cases. Every listed element was materialised and
each run carries an identity record. ``Snapshot scorer'' is the scorer
file of the review snapshot; ``revised scorer'' is the scorer file of the
pinned development commit placed in the snapshot harness, which is how
the scorer-file comparison is built (\S\ref{sec:compA}).}
\label{tab:cases}
\setlength{\tabcolsep}{4pt}
\begin{tabular}{@{}>{\raggedright\arraybackslash}p{0.20\linewidth}>{\raggedright\arraybackslash}p{0.13\linewidth}>{\raggedright\arraybackslash}p{0.61\linewidth}@{}}
\toprule
Scenario & Kind & What the re-execution shows \\
\midrule
\code{NLB-v3-CX-CO-002} & probe run &
Figure~\ref{fig:case}. Candidate passes before, fails after on the added
type check; stored reference trajectory passes throughout. \\
\code{NLB-v3-EX-DE-008} & probe run &
The same type-axis pattern. Kept here because its stored reference
trajectory is contestable on another axis (see below). \\
\code{NLB-v3-CX-AT-003} & probe run &
Instruction freedom. A candidate with a transition of 8\,s instead of
1\,s passes at the first probe and at the pinned commit; no check was
added. A narrow contrast, not a general proof of preservation. \\
\code{NLB-v3-EX-CO-004} & stored run &
A model removed a blur effect and added a saturation effect on one clip.
Snapshot scorer: \textsc{fail} (the ``no blur on this clip'' check
failed). Revised scorer: \textsc{pass}. Same scenario file, same stored
state pair. \\
\code{NLB-v3-EX-CO-009} & stored run &
A model made no tool call; the state is unchanged. Snapshot scorer:
\textsc{pass} (both existence checks held on the unchanged state).
Revised scorer: \textsc{fail} on both. \\
\bottomrule
\end{tabular}
\end{table}

\paragraph{The figure case in detail.}
For \code{NLB-v3-CX-CO-002} the pinned harness was run at five points: the
commit before the change, the commit of the change, the constraints of
the change applied to the earlier code and states, the code of that
commit applied to the earlier scenario, and the pinned development
commit. The candidate passes at the first and the fourth and fails at the
other three, always on the type check alone. The fourth point matters
because the commit also changed a model file: that change by itself does
not affect the verdict. The same pair of final states was judged at all
five points.

\paragraph{A stored trajectory that passes and is still contestable.}
\code{NLB-v3-EX-DE-008} asks: ``Add a 2-second clip from
\code{av\_media\_3} after \code{video\_clip\_2}, then place a
cross-dissolve transition between them.'' The two seconds are the length
of the clip; nothing here concerns the length of a transition. The
candidate again swaps the transition type, and the pattern is the one of
Figure~\ref{fig:case}: not rejected before the type check, rejected after
it, with the stored reference trajectory passing both.
The stored reference passes, but its transition joins
\code{video\_clip\_2} to the pre-existing \code{video\_clip\_3} and does
not touch the newly added clip; compliance with ``between them'' therefore
remains contestable.
The added clip starts at 20\,s, after \code{video\_clip\_3}, and no
check, before or after, looks at where it is or at what the transition
joins.
We report this as an observation made while materialising the
states. It is not counted among the candidate sites, it is not labelled a
defect or a reference error, and neither the stored trajectory nor a
constraint was changed. It is the plainest example we have of why
agreement between a stored trajectory and the checker does not establish
that the trajectory follows the instruction.

\section{Mutation specifications and coverage}
\label{app:mutations}

\paragraph{Shared condition.}
A scenario is probed when it has a stored reference trajectory, every
call of the trajectory succeeds and the trajectory passes the grader. This
holds for 633 scenarios; 7 of the 640 feasible scenarios have none.
A \emph{trial} is one modified trajectory that was run, whether or not its
calls succeeded. A \emph{candidate} is a trial whose calls all succeeded
and which passed.

\newpage
\paragraph{Rules.}
\begin{description}[leftmargin=1.2em,itemsep=1pt,topsep=2pt]
\item[M1] For a trajectory with at least two steps, each step in turn is
  left out and the rest is run.
\item[M2] For each step, the argument names \code{clip\_id},
  \code{caption\_id}, \code{effect\_id}, \code{transition\_id},
  \code{track\_id}, \code{media\_id} are examined in that order. The first
  one present is taken unless its value is not a string, begins with
  \code{\$}, or names an entity the trajectory itself removes. The trial is
  a single call that removes that entity. No other step is run. This is
  not the trajectory with one step replaced.
\item[M3] The first step whose \code{clip\_id} is a string literal, in a
  fixture that holds another clip, has that argument replaced by the
  first other clip in the order the fixture lists them. One trial per
  scenario.
\item[M4] The first argument, in step order and then in the order the
  arguments are written, whose value is an integer or a float is
  increased by 7. Arguments named \code{index} and boolean values are
  skipped. One trial per scenario.
\item[M4-full] As M4, for every eligible argument of every step.
\item[M5] String arguments on a fixed list. \code{text}, \code{name},
  \code{file\_path}, \code{label}, \code{title}: the value gets the prefix
  \code{MUTATED\_}. \code{transition\_type}, \code{effect\_type}: the
  value is replaced by the first different entry of the script's list of
  valid kinds. Identifier arguments and \code{entity}, \code{action},
  \code{type}, \code{alignment}, \code{easing} are excluded. A string
  argument on neither list is not modified.
\end{description}

\paragraph{Counts.}
Table~\ref{tab:trials} gives trials and candidates for the first and the
last stored candidate list of each round, and whether running the pinned
script again returns the stored list. Trials and candidates in one row
come from one list. We compute no rate from them: trial counts depend on the
corpus state at the time, and a rate would mix the classes' different
site rules.

\begin{table}[h]
\centering\footnotesize
\caption{Trials and candidate sites by class, each pair from one stored
candidate list. ``Re-run'' states whether a new run of the pinned script
on the tree of the list's own commit returns a list identical in keys,
payloads and trial counts. Such a match is a fact about the new run; it
is not proof of the identity of the executable that wrote the list. A
dash under M2 means the list holds no M2 candidate.}
\label{tab:trials}
\setlength{\tabcolsep}{5pt}
\begin{tabular}{@{}lrrcrrc@{}}
\toprule
 & \multicolumn{3}{c}{First list of the round} & \multicolumn{3}{c}{Last list of the round} \\
\cmidrule(lr){2-4}\cmidrule(lr){5-7}
Class & Trials & Candidates & Re-run & Trials & Candidates & Re-run \\
\midrule
M1      & 1{,}200 & 36  & identical & 1{,}192 & 18  & identical \\
M2      & 1{,}099 & --- & identical & 1{,}095 & 0   & identical \\
M3      & 527     & 5   & identical & 527     & 3   & identical \\
M4      & 515     & 79  & identical & 515     & 23  & identical \\
M4-full & 1{,}163 & 312 & see text  & 1{,}163 & 165 & identical \\
M5      & 455     & 118 & see text  & 455     & 54  & identical \\
\bottomrule
\end{tabular}
\end{table}

\paragraph{The first list of the second round.}
On the pinned trees we tested, this list (430 candidates) is not
reproduced as a whole. A run on the tree of its own commit lists 390
candidates and a run on the parent commit lists 436. Each of the 430
stored entries is regenerated with an identical payload by one of those
two runs: 428 by the run on the parent and the remaining 2 by the run on
the commit's own tree. These are two separate runs, and we do not present
them as one run with 430 results. A working tree in which the edits of
that commit were only partly applied is a possible explanation; it is not
an established fact. The 527 remains the number of unique candidate sites
recorded in the lists. The other six stored lists are each returned as a
whole by a run on the tree of their own commit.

\paragraph{Before the first list.}
A new run on the tree that precedes the first list finds ten
deletion-only (M2) passes.
The development history reports that the probe's first run found 35. We
found no item-level record of the 35 and did not reproduce it, so it
stays a reported, unverified number. The ten does not correct it, the
difference between the two is not an effect of a repair, and neither is
part of the 527.

\section{Representative defect classes}
\label{app:defects}

Table~\ref{tab:defects14} lists 14 representative classes with the layer each was found in, the direction of the error
and where it is recorded. They are representative, not exhaustive, and
they are not a subset of the 20 classes of the predicate audit:
4 of the 14 rows come from that audit and 10 from the version-control
record of defects. Of the 20 audit classes, 5 map to one of the rows, 4
are only related to a row and 11 have no row.

\begin{table}[h]
\centering\footnotesize
\caption{Representative defect classes. For each row the outcome changes
in the direction the row states: a \emph{false success} is a wrong
outcome that passed before the repair, a \emph{false failure} a correct
outcome that failed before it. The source is a repair commit in the
benchmark's development history, listed for each row in the audit
repository, or a class of the predicate audit. No row is a count of
candidate sites.}
\label{tab:defects14}
\setlength{\tabcolsep}{4pt}
\begin{tabular}{@{}>{\raggedright\arraybackslash}p{0.32\linewidth}>{\raggedright\arraybackslash}p{0.20\linewidth}>{\raggedright\arraybackslash}p{0.20\linewidth}>{\raggedright\arraybackslash}p{0.20\linewidth}@{}}
\toprule
Class & Layer & Direction & Source \\
\midrule
Direction unenforced & scorer predicate & false success & repair commit \\
Deletion read as change & scorer predicate & false success & repair commit \\
Existence filters ignored, lenient side & scorer predicate & false success & repair commit \\
Existence filters ignored, strict side & scorer predicate & false failure & repair commit \\
Preservation blind spot & scorer predicate & false success & repair commit \\
Tolerance misrouting & scorer predicate & either & repair commit \\
Silent-False operator & scorer predicate & false failure & repair commit \\
Type coercion fall-through & scorer predicate & false failure & repair commit \\
Identifier reissue & tool executor & false failure & repair commit \\
Move became trim & tool executor & false success & repair commit \\
Name that lies & scorer predicate & false success & predicate audit \\
Vacuous call shapes & scorer predicate & false success & predicate audit \\
Missing-baseline pass & scorer predicate & false success, direct callers only & predicate audit \\
Overlay miscounted as lane & structural check & false failure & predicate audit \\
\bottomrule
\end{tabular}
\end{table}

The number of direction constraints depends on the corpus state: 116 at the v3.1 pin and in
the snapshot copy, 115 at the repair commit (August 2026) and at the pinned
development commit, in each case including 7 whose declared direction is
\code{any} (so 109 and 108 with \code{increase} or \code{decrease}).
The Direction column gives the error per row: a row whose
defect made the grader too strict cannot be shown by a candidate that
passed before the repair and fails after.

\section{Campaign accounting}
\label{app:accounting}

\paragraph{Keys and rounds.}
A site key is (class, scenario, step) for M1--M3 and (class, scenario,
step, parameter) for the value classes. Round~1 recorded 120 sites and
round~2 recorded 430. The numeric class of round~1 (M4) and of round~2
(M4-full) share a site when scenario, step and parameter agree, which
happens 23 times, so the rounds hold $120 + 430 - 23 = 527$ unique sites.
The candidate lists were stored at seven stages. Round~1: 120, 114, 53
and 44 sites. Round~2: 430, 381 and 219. The last lists hold
$44 + 219 - 23 = 240$ unique sites.

\paragraph{Labels that disagree.}
For 6 of the 23 shared sites the round-1 and round-2 labels
differ: five were read as freedom in round~1 and as a defect (three) or a
reference error (two) in round~2, and one the other way round.
Table~\ref{tab:ledger} follows the round-2 label, which is the rule the
audit's accounting used; it is not a new judgment.
The round-2 records label 193 of 381 entries a defect. That 193 and
the 193 sites of Table~\ref{tab:ledger} labelled freedom are different
sets that happen to have the same size.

\paragraph{The 22 weak closures.}
For 22 path sites the check that was added pins the file name the
instruction quotes, and the audit recorded the candidate as blocked
against a variant that changes the name. The probe's own candidate
changes the directory and keeps the name, so it still passes and the
sites remain in the last list. A
constraint on the full path rejects all 22 path candidates: at the pinned commit,
for each of the 22 sites, the stored reference trajectory passes and the
recorded path candidate fails under one synthetic constraint on the
media path, while both pass the scenario's own constraints. This is a new
result with a constraint written for the check; it is in no corpus, and
whether a path should be pinned is an authoring question it does not
answer.

\paragraph{How constraints changed.}
We recounted every commit that touched the corpus between the v3.1 pin and the pinned development commit, comparing each scenario's
constraint entries before and after by their canonical form. The four
commits that carried the probe-driven changes only add entries: 75, 182,
43 and 9.
Under the rule, a fifth commit edits 11 entries in place (same position,
same predicate) and replaces 2 more by a different predicate, with a net
of one added entry.
Three earlier repair commits also change entries. Over the whole lineage
361 entries were added and 51 were removed or changed: 40 edited in
place, 10 replaced by another predicate and 1 deleted without
replacement, a net of 310. The one deletion lies in an earlier repair commit and is
offset there by an addition in another scenario, so the total constraint-list length across scenarios at each commit
does not show it.

\section{Additional results on stored records}
\label{app:rejudge}

\paragraph{The scorer-file comparison by check.}
Table~\ref{tab:signs} splits the 894 changed records by the check that
fails on one side. Every changed record was judged from a stored state
pair on both sides.

\begin{table}[h]
\centering\footnotesize
\caption{The scorer-file comparison: changed records by direction and by
the named check that fails before or after. Re-executed; agrees record by record with the audit's recorded
rescoring results.}
\label{tab:signs}
\setlength{\tabcolsep}{6pt}
\begin{tabular}{@{}llr@{}}
\toprule
Direction & Check that fails on the failing side & Records \\
\midrule
fail to pass & \code{entity\_not\_exists} & 433 \\
fail to pass & \code{entity\_count\_changed} (one of them with \code{unchanged\_except}) & 45 \\
fail to pass & \code{attribute\_equals} & 4 \\
pass to fail & \code{entity\_exists} & 397 \\
pass to fail & \code{unchanged\_except} & 12 \\
pass to fail & \code{attribute\_changed} & 3 \\
\midrule
 & & 894 \\
\bottomrule
\end{tabular}
\end{table}

The changed records lie in 26 scenarios. An intermediate scorer file,
from the commit just before the audit's predicate repairs, gives the same
894 changes against the snapshot scorer and none against the revised one: on these stored records the later repairs change no verdict.

\paragraph{Coverage by arm.}
Of the 94{,}080 feasible records, 85{,}898 were judged from a state pair
and 8{,}182 were retained as failures. Of the 23{,}520 non-feasible
records, 21{,}637 were judged from detector fields (10{,}814 ambiguous,
10{,}823 infeasible) and 1{,}883 were retained (946 and 937). For every
detector-judged record the recomputed verdict equals the stored one, and
none of the retained records had a stored success.
In step~3 of Table~\ref{tab:rejudge}, 29{,}058 of the 31{,}899 feasible records of the constraints-only
scenarios were judged from a state pair, 9{,}970 of the 10{,}878 of the input-changed scenarios and
46{,}870 of the 51{,}303 of the unchanged ones.
The retained records keep their verdict under the recorded policy only;
the statement does not extend to other policies. Of the 10{,}065 retained records, 7{,}140
lie in 3 rows whose runs were attempted and mostly did not complete.

\paragraph{The recorded $+$797 and the re-execution.}
The audit's recorded rescoring totals are 24{,}240 feasible successes
for v3.1 and 25{,}037 for v3.2, a net $+$797. Their declared generator scripts describe the recorded
constructions, but do not establish which modules the original executions
imported.
Our reconstruction reproduces the aggregate using the snapshot
harness with the revised scorer file on one side and the development
implementation with the revised corpus on the other. Along this measured
path, $+$495 occurs with the corpus and scorer file held constant, followed by $+$302
with the development implementation held constant. Matching the historical aggregates does
not establish historical executable identity, and this ordered
decomposition is not an interaction-free causal estimate.
We keep $+$797 as a recorded aggregate and do not interpret it as a
corpus-only change. The row statistics of that aggregate (median $+$0.83 pp; 42 rows up, 6 down, 7 unchanged; rank
correlation 0.9987) describe it and are not carried over to
the $+$302 comparison.
The audit's rescoring records store one aggregate per row, so they give
no record-level sign split for this step.

\paragraph{The new corpus comparison by row.}
For the new comparison only (same development implementation, corpus
v3.1 to v3.2), 35 rows go up, 13 go down and 7 are unchanged;
the median change is $+$0.26 pp of a row's feasible records and the rank
correlation of row success rates is 0.9990.

\paragraph{The step between scorer file and implementation.}
In the implementation step of Table~\ref{tab:rejudge}, all 584
fail-to-pass records fail
\code{attribute\_equals} in the snapshot harness and pass every check in the
development tree, and all 89 pass-to-fail records fail
\code{entity\_not\_exists} in the development tree only. The replaced
module's diff includes a change to how an effect is found by its
identifier, which is consistent with that pattern. The diagnostic replaced the whole data-model module (models.py). It isolates no single change, it does not say
which tree judges correctly, and no label or defect class is assigned to
the 18 scenarios; the candidate counts of \S\ref{sec:findings} are
unaffected.

\paragraph{Input-changed records.}
Of the 9{,}970 judged records of the input-changed group, 5{,}900 have a
stored
initial state equal to the state the revised fixture builds and 4{,}070
do not. All remain counterfactual, because instructions may also differ;
the 5{,}900 are not evidence from a rerun.

\paragraph{A recorded sensitivity check, not re-executed.}
An audit record states that adding strict preservation constraints, in
memory, to 273 scenarios turns 2{,}132 of 40{,}131 stored records from
pass to fail. We did not execute it again; the figures are recorded only,
and which modules that run imported is not known.

\section{Evidence status and reproducibility manifest}
\label{app:status}

The re-execution used read-only exports of pinned commits.
Immediately before each run, every file of the export was read again and
compared with the pinned content, and a run did not start on a mismatch.
Every run stored the commit and file hashes of the scorer,
validator, runner, tools, fixtures and probe, two corpus fingerprints,
the hash of the analysis code that drove the run, the interpreter and
library versions, the external programs found through the search path,
the command and the hash of the output. The runs were executed on a Someple Inc.\ server through a coding agent at the author's direction; they
do not establish public reproducibility. A rebuild with a different search path differs from the
stored outputs only in the recorded path string.

\paragraph{Pinned identities.}
Table~\ref{tab:manifest} lists what the re-execution was pinned to. A
corpus has two fingerprints because the audit's records used two
definitions: one over the bytes of every scenario file, one over three
parsed fields per scenario (fixture, constraints, instruction turns).
They are not comparable with each other. The snapshot corpus is a
renamed copy of the corpus at the v3.1 pin; it differs from it in
those three fields in one scenario's instruction text only.

\begin{table}[h]
\centering\footnotesize
\caption{Pinned identities of the re-execution. Hashes are abbreviated;
the full values are in the run records. The interpreter and library
versions are those of the one environment the runs used.}
\label{tab:manifest}
\setlength{\tabcolsep}{4pt}
\begin{tabular}{@{}>{\raggedright\arraybackslash}p{0.30\linewidth}>{\raggedright\arraybackslash}p{0.66\linewidth}@{}}
\toprule
Item & Identity \\
\midrule
Review snapshot (harness, corpus, rescoring script) &
commit \code{58afb977}; scorer file \code{0f676ccb}; corpus file fingerprint \code{2c758080} \\
Development tree (revised scorer, revised corpus) &
commit \code{206e1838}; scorer file \code{58893242}; contract digest
\code{71c96a519562}; corpus fingerprints \code{117b855f} (files) and \code{af4834d8} (fields) \\
Corpus at the v3.1 pin &
commit \code{64668e09}; field fingerprint \code{4781a34f} \\
Scorer before the audit's predicate repairs &
commit \code{6876b0dd}; scorer file \code{e649df92} \\
Interpreter and libraries &
Python 3.12.3, pydantic 2.13.5, PyYAML 6.0.3 \\
Raw run logs & 55 files, 117{,}600 records; every file hash matches its entry in the snapshot manifest \\
\bottomrule
\end{tabular}
\end{table}

\paragraph{Replaced modules.}
The scorer-file comparison runs the revised scorer inside the snapshot
harness. That is one replaced file, and the run record holds its diff.
The harness is otherwise the snapshot one, so the comparison is a
statement about the scorer file, not about the development tree as a
whole.

\paragraph{The audit repository.}
\url{https://github.com/Junha-Jang/nle-bench-audit} is cited at its first
commit, \auditcommit; it has no tagged version. Its licence is \code{CC-BY-NC-4.0},
with an added permission to reproduce or check this paper's results;
neither covers the two stored model responses. That commit identifies
the packaging only. The results stay pinned to the benchmark commits of
Table~\ref{tab:manifest}, and the repository records the source of
every file it holds. It contains neither the analysis code nor the raw
logs or the corpora.
Its command \code{python -m nlebench\_audit} reads only the checkout.
\code{verify} compares every file with a measured manifest and every
copied benchmark module with its recorded hash. \code{tables}
recounts dev-split candidate summaries from the site table and
dev-split verdict comparisons from the stored per-record verdicts; it
judges no state. \code{fixtures} runs the 69 predicate test cases and their meta-tests. \code{cases} re-runs the reference and candidate steps of
the three probe cases at the stages held. \code{stored-cases} judges the
two stored state pairs with the snapshot harness under the snapshot
and the revised scorer file. For these the repository carries the
benchmark modules each command loads, as unchanged files of five
commits, so no separate benchmark checkout is needed; the module sets
are what these commands import, not the benchmark. \code{fingerprint}
still needs a corpus directory, and none is included.
\emph{Case coverage.} The two type-check cases were judged
at five points in the analysis; the repository replays four. The fifth,
the code before the repair with the new constraints, used a scenario
assembled for that test and is not included. The repository still shows
the added check alone: two stages run one code commit with the same
fixture and steps on scenario files that differ in their constraints
only, and the candidate passes the first and fails the second.
\emph{One change to scenario files.} Six scenario files of the probe
cases differ from their source commits in one metadata value: the
annotator's local account name is replaced by a placeholder. Fixture,
constraints and instruction turns are unchanged, the repository records
the hash of each source file next to the hash of the file it holds, and
every stage returns the recorded verdict on the held files.
\emph{Scope of the scenario-level records.} For the 800-scenario corpus
analyzed in this paper, scenario-level records in the audit repository
cover the dev split only. The full-corpus totals cannot be recounted
from those exported records, and the recorded judgments for omitted
items cannot be inspected from them. Some retained dev-split items also
omit notes that refer to test-split scenarios; the exported reasons and
limitations are therefore not complete.
\emph{Not possible from the repository:} running the probes, whose
scripts and dev-split candidate entries are included but which need the
full corpus at each commit; judging the stored records again; and
rebuilding the re-executed outputs, which need the raw logs, the analysis
code and the full source.
\emph{What the repository holds.} The probes and their candidate lists,
the adjudication and constraint-addition records, the predicate-audit
record with its test cases, the per-record rescoring results and the
preservation records are held as files, with scenario-level entries for
the dev split only. Beyond this split restriction, two have further
limitations: the probe scripts cannot be run from this checkout alone,
and the rescoring results support a dev-split recount, not a new
judgment. None of this is an independent check of a label or a number.

\paragraph{Time.} The re-execution took about 80 seconds of wall-clock
time on a 64-thread server for the stored-record judgments, the
predicate test cases and the recounts together. The time and human
effort of the original audit were not recorded and are not estimated.

\paragraph{The 168 sites whose block record names only the site.}
During the audit, 274 of the sites that left the lists had a block record. For 106 the record
holds the
candidate's values, and they equal the generated ones. For 168 it names
only the site. That split is a property of the historical records and is
unchanged. Table~\ref{tab:status} reports the 168 in separate columns,
because the columns are different kinds of evidence.

For all 168 site-key-only block records, a regenerated candidate
passes before the repair and fails after it on a constraint the repair
added, while the stored reference passes both (verdict pattern
reproduced).
This is a statement about verdicts. It does not say that 168 repairs were
verified, that 168 defects were confirmed, or that 168 historical
candidates were recovered.

\begin{table}[h]
\centering\scriptsize
\caption{The 168 sites, with the kinds of evidence kept apart. The blocking check is what the checker requires once it is added, not validated user intent. The instruction rationale is a pointer to the agent-generated adjudication record;
the re-execution neither produced nor tested it.}
\label{tab:status}
\setlength{\tabcolsep}{3pt}
\begin{tabular}{@{}>{\raggedright\arraybackslash}p{0.13\linewidth}>{\raggedright\arraybackslash}p{0.14\linewidth}>{\raggedright\arraybackslash}p{0.20\linewidth}>{\raggedright\arraybackslash}p{0.15\linewidth}>{\raggedright\arraybackslash}p{0.13\linewidth}>{\raggedright\arraybackslash}p{0.17\linewidth}@{}}
\toprule
Sites & Historical record & Mechanical result, re-executed & Blocking check & Instruction rationale & Historical input provenance \\
\midrule
162 value sites (M4-full 138, M5 24) &
block record names the site only &
verdict pattern reproduced, 162 of 162; only constraints changed between
the two commits &
one added constraint per site separates candidate and stored trajectory &
agent-generated record linked for each; not re-assessed &
recorded intended and used values compared with the regenerated
candidate: equal \\
6 step-drop sites (M1) &
block record names the site only &
verdict pattern reproduced, 6 of 6; the scorer also changed in that
commit, and the constraint change alone gives the same verdicts &
one added constraint per site &
agent-generated record linked for each; not re-assessed &
dropped step equals the record; whole-reference identity with the
historical run \emph{unverified} \\
\bottomrule
\end{tabular}
\end{table}

For six step-drop sites, the deleted step matches the historical record
and the complete reference lists agree between the pinned generation and
pre-repair trees. The resulting reconstructions reproduce the
verdict pattern. The historical record does not preserve the full
reference list, so identity with the complete input of the historical run
remains unverified.

One of the 162 has a historical record that differs from what was
committed. For \code{NLB-v3-ST-CO-006} the audit's record names a
constraint on an audio track and records that the stored trajectory did
not pass. The committed constraint is on a video track; under it, the
new run has the stored trajectory passing and the candidate failing.
These are two separate facts. The new run does not reproduce the
historical constraint, and the historical statement that a reference pass
is recorded for 161 of the 162 sites removed in the second wave is
unchanged.

\paragraph{Status of the other results.}
\emph{Candidate sites:} 527 unique sites over two rounds and 240 in the
last lists are historical records; six of the seven stored lists are
returned as a whole by a new run and the seventh only entry by entry
across two runs (App.~\ref{app:mutations}).
\emph{The 106 sites with recorded values:} not run again.
\emph{Worked cases:} states, per-check verdicts and identity records for
five cases (App.~\ref{app:cases}).
\emph{Stored run records:} the scorer-file and direction-option
comparisons are recorded and re-executed, equal record by record
(\S\ref{sec:rejudge}); the implementation step and the comparison across
corpus versions are re-executed results with no record-level counterpart in the audit's records.
All of them are runs on a Someple Inc.\ server.
\emph{Null agent, predicate test cases, constraint history, path candidates:}
re-executed or recounted (\S\ref{sec:findings},
App.~\ref{app:accounting}).
\emph{Checks beside these runs:} none of the above has been
reproduced outside this project, no label has a human rater, and no
evaluated agent was run. A separate recount checked the table arithmetic and raw-input links; these checks do not independently confirm the semantic judgments or establish public reproducibility. The recount is a program written apart from the analysis code, which it does not import. For all
117{,}600 records it read the raw logs again, compared each raw line and
each stored state with its hash in the snapshot, derived each record's
eligibility again, rebuilt the scenario groups from the two pinned
corpora, and recomputed the signed changes of every comparison in
Table~\ref{tab:rejudge}, the feasible successes of each run, the group
counts and the row statistics from the per-record verdicts of the new
runs. It took those verdicts
as given and graded nothing. It is separately written code inside this
project: not a human rater, another laboratory or an independent grader.
A rebuild from a fresh clone in a fresh environment, compared strictly
with the stored outputs, found no unexplained difference; that too is a
rebuild on the same machine.

\paragraph{Raw inputs of the stored records.}
All 55 raw logs were read. Each file's hash and record count match the corresponding entries in the
snapshot manifest, and the hash of each of the 117{,}600 raw lines matches its
per-record hash in the snapshot.
107{,}535 records contain an initial/final state pair across all arms; only
85{,}898 are feasible records eligible for state-based re-judging. The
1{,}883 non-feasible records that lack detector fields also have no state
pair. These are counts of what the raw logs hold, confirmed by a second
reader written independently of the inventory code. They are not counts
of anything re-judged; what was re-judged is in \S\ref{sec:coverage}.

\end{document}